\documentclass{manuscrit}
\usepackage[hidelinks]{hyperref}
\usepackage{amsmath,amssymb,graphicx}
\newcommand{\stackedfigure}[2]{%
  \vbox{\offinterlineskip
    \hbox{\includegraphics[width=#1]{Figures/#2a.eps}}%
    \hbox{\includegraphics[width=#1]{Figures/#2b.eps}}%
  }%
}
\newcommand{\eps}{\varepsilon}
\newcommand{\dd}{\mathrm d}
\newcommand{\tl}{\widetilde{\Lambda}}
\newcommand{\bX}{\boldsymbol X}
\newcommand{\bU}{\boldsymbol U}
\newcommand{\bV}{\boldsymbol V}
\title{A fractional power law for binary neutron star tides}
\author{Hisham Anwer\textsuperscript{1,2}\,
\href{https://orcid.org/0000-0001-7486-0079}{%
  \raisebox{-0.12em}{\includegraphics[height=.85em]{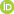}}}\\[3pt]
\small \textsuperscript{1}Physics of Universe Program, Zewail City of Science, Technology and Innovation, Giza, Egypt\\
\small \textsuperscript{2}Department of Physics, Faculty of Science, Cairo University, Giza, Egypt\\
\small \href{mailto:hisham@cantab.net}{hisham@cantab.net}}
\date{}
\hypersetup{pdftitle={A fractional power law for binary neutron star tides},pdfauthor={Hisham Anwer}}

\begin{document}
\raggedbottom
\twocolumn[\begin{@twocolumnfalse}
\maketitle
\begin{abstract}
A sharp phase transition in dense matter predicts two linked crossings in the tidal deformability of a neutron star binary. At fixed mass ratio the heavier star reaches the threshold first as the chirp mass increases, followed by the lighter star. We derive the stellar law behind this pattern on a connected stable branch. Comparing stars at the same gravitational mass removes the regular shift along the dilute sequence and leaves a tidal contribution cubic in the core radius. For a nonzero coefficient, the residual grows as the three halves power of the mass excess above threshold. The threshold star and the density jump fix the coefficient and thereby fix both crossing amplitudes. As the crossings approach equal masses, the binary tidal contrast at the threshold chirp mass scales as $(1-4\eta)^{3/4}$ for a nonzero onset coefficient, where $\eta$ is the symmetric mass ratio. Independent integrations recover the predicted coefficient within $0.30\%$ for two SFHo sequences. A curvature estimator at two mass steps resolves both sharp crossings and quantifies their suppression by pressure rounding.
\end{abstract}
\vspace{1.0em}
\end{@twocolumnfalse}]
\section{Introduction}

Tidal deformability connects the structure of a neutron star to the gravitational waveform of its inspiral \cite{Flanagan,GW170817}. Nuclear neutron skin studies connect the symmetry energy to predictions for stellar radii and tidal deformabilities \cite{Fattoyev,AnwerAdel,Reed}. A first order phase transition introduces a separate question about the local shape of the tidal sequence. As a dense core first forms, what is the leading change in deformability at fixed gravitational mass?

The onset of a dense core can generate singular curvature in the stellar mass--radius relation \cite{Lindblom} and alter global stellar properties \cite{Bejger}. Han and Steiner examined how sharp transitions change stellar tides and relations among binary tidal observables \cite{HanSteiner}. Inspiral and postmerger studies probe strong transitions \cite{ChatHan,Bauswein}. Equations of state with different transition densities can yield nearly identical tides \cite{RaithelMost}, and population methods test for the presence and order of a transition \cite{LaskyEtAl}. The local expansion isolates which mass dependence is fixed by the formation of the core and which coefficient must be computed from the stellar model.

We compare the hybrid star with the dilute reference at the same gravitational mass. Matching the mass cancels the leading displacement along the dilute sequence. The remaining structural perturbation is cubic in the core radius $a$, while the direct tidal junction contributes at order $a^5$ \cite{Takatsy}. Since the mass excess starts at order $a^2$ on the connected stable branch, a nonzero cubic coefficient gives a $3/2$ power of the mass excess above threshold. The tide and its first mass derivative are continuous across onset, while its curvature is singular.

In a binary at fixed mass ratio, the heavier star reaches the threshold at a lower chirp mass than the lighter star. Each crossing therefore samples the same stellar onset against a different companion tide. We derive how the common stellar coefficient sets both crossing amplitudes and how their approach to equal masses gives the $(1-4\eta)^{3/4}$ contrast, where $\eta$ is the symmetric mass ratio. We check the amplitude by independent stellar integrations and use a curvature estimator to quantify how a finite transition width rounds the crossings.

\section{The fixed-mass tidal law}\label{sec:fixed-mass}
At a Maxwell transition, a dense core forms at a pressure where the energy density jumps. For a cold spherical star in units $G=c=1$, let $p_t$ be the transition pressure, $\eps_-$ and $\eps_+$ the limiting energy densities on the dilute and dense sides, and $a$ the radius of the dense core. Define
\begin{equation}
 A=\frac{2\pi}{3}(\eps_-+3p_t),\quad
 j=\frac{2(\eps_+-\eps_-)}{\eps_-+3p_t},\quad d_0=Aj.
 \label{aj}
\end{equation}
The dilute sequence is rising, and $j$ is the density jump divided by its Seidov critical value. We consider $0<j<1$ \cite{Seidov,Kaempfer,Alford}. Both phases are smooth up to the interface, with a common piecewise smooth envelope and regular exterior matching. We compute linear static tides of the spherical backgrounds.

The dense core perturbs the envelope through a regular structural shift and a singular excess-mass mode. Let $h$ be enthalpy with $\dd h=\dd p/(\eps+p)$, $v=m(r)/r$ with $m(r)$ the mass enclosed by areal radius $r$, and $z=rH_\ell'/H_\ell-\ell$, where $H_\ell$ is the electric tidal perturbation of degree $\ell$ and the prime is a radial derivative \cite{Hinderer,Damour}. The central variational modes are $U=(1,0,0)^{\mathsf T}+O(r^2)$ and $V=r^{-1}(1,1,\ell)^{\mathsf T}+O(r)$. Their surface images $\bU,\bV$ act on $\bX=(M,R,\Lambda)$, the mass, radius and dimensionless quadrupolar deformability. The components of the surface vectors are $(U_M,U_R,U_\Lambda)$ and $(V_M,V_R,V_\Lambda)$. The regular mode differentiates the dilute sequence with respect to central enthalpy, so $U_M>0$. The singular mode transports the excess central mass. With $\alpha=A(1-j)$, core matching gives
\begin{equation}
 \bX(a)-\bX_t=\alpha a^2\bU+d_0a^3\bV+O(a^4).
 \label{normal}
\end{equation}
At fixed hydrostatic structure, the jump in the tidal variable supplies a bounded interface mismatch \cite{Damour,Postnikov,Takatsy}. The interface jump approaches $-3(\eps_+-\eps_-)/(\eps_++3p_t)$, which lies in the basin of the regular Riccati root. Decay at rate $2\ell+1$ in $\ln r$ carries the mismatch to fixed radius at order $a^{2\ell+1}$, or $a^5$ for the quadrupole.

At fixed gravitational mass, the regular change along the dilute sequence cancels. Shifting the dilute reference enthalpy by $\alpha a^2$ first removes the order-$a^2$ regular response. About that shifted reference the envelope perturbation is $O(a^3/r+a^4)$. The nonlinear source projects into the central regular mode with measure $\dd r/r$ and into the singular mode with measure $\dd r$. Its leading correction is therefore $O(a^4)\bU$, and corrections to the singular amplitude start at order $a^5$. Subtracting the dilute response to the remaining mass shift cancels the regular column, including its quartic term. This gives
\begin{align}
 \Delta\Lambda &\equiv \Lambda(a)-\Lambda_-(M(a)) \notag\\
 &=d_0P\,a^3+F_\Lambda a^5+O(a^6),\\
 P&=V_\Lambda-U_\Lambda V_M/U_M .\label{proj}
\end{align}
Here $\Lambda_-(M)$ is the deformability of the dilute branch continued above threshold. The projection $P$ is the tidal contribution of the propagated $1/r$ mode at fixed mass. The coefficient $F_\Lambda=\nu_5P+d_0\alpha\partial_{h_t}P+T_\Lambda$ includes the local fifth-order excess-mass amplitude $\nu_5$, the change of the projected mode along the dilute sequence, and the attenuated junction $T_\Lambda$. The mass component of the nonlinear source has an additional $r^2$ factor because $r v'=4\pi r^2\eps(h)-v$. This factor places the nonlinear mass contribution beyond order $a^5$.

The mass excess begins at order $a^2$, so the cubic core contribution gives a three-halves power of the mass excess. Write $x=M-M_t$ with $M_t$ the dilute threshold mass. The mass expansion is $x=ka^2+da^3+ea^4+O(a^5)$ with $k=\alpha U_M>0$ and $d=d_0V_M$. The quartic mass coefficient $e$ and the fifth-order tidal terms are given in Appendix~\ref{app:matching}. Reversion starts with $a=\sqrt{x/k}-(d/2k)(x/k)+O(x^{3/2})$. For $x>0$ the residual is $C_3 x^{3/2}+C_4x^2+C_5x^{5/2}+O(x^3)$, where
\begin{align}
 C_3&=d_0P/k^{3/2},\notag\\
 C_4&=-3dC_3/(2k^{3/2}),\notag\\
 C_5&=F_\Lambda/k^{5/2}
       +C_3\left(\frac{21d^2}{8k^3}-\frac{3e}{2k^2}\right).
 \label{ccoeff}
\end{align}
The residual vanishes below onset. When $C_3\ne0$, the tide has no finite quadratic Taylor coefficient at $M_t$. If $P=0$, $C_3$ and $C_4$ both vanish, and the first possible one-sided fractional term is of order $x^{5/2}$.

\section{Two crossings in the binary tide}
The binary crosses the stellar threshold twice as the chirp mass increases at fixed mass ratio. Let $m_1\ge m_2$, $\eta=m_1m_2/(m_1+m_2)^2$, $\mathcal M=\eta^{3/5}(m_1+m_2)$ the chirp mass, and the fractional mass asymmetry $\zeta=\sqrt{1-4\eta}$. The effective adiabatic tide is $\tl=w(\zeta)\Lambda(m_1)+w(-\zeta)\Lambda(m_2)$ with $w(z)=(13-11z)(1+z)^4/26$ \cite{Flanagan,Wade}. The component masses are
\begin{equation}
 m_{1,2}=2^{1/5}\mathcal M(1\pm\zeta)(1-\zeta^2)^{-3/5}.
 \label{binarymasses}
\end{equation}
With $\mathcal M_t=2^{-1/5}M_t$, define $D=\tl(\mathcal M,\zeta)-\tl(\mathcal M,0)$ and $s=(\mathcal M/\mathcal M_t-1)/\zeta$. The component mass offsets are $M_t\zeta(s\pm1)+O(\zeta^2)$, so
\begin{align}
 D &= B_t\zeta^{3/2}\mathcal F_{3/2}(s)+O(\zeta^2), \label{binary}\\
 B_t &= C_3M_t^{3/2}/2,\notag\\
 \mathcal F_q(s)&=(s+1)_+^q+(s-1)_+^q-2s_+^q ,\notag
\end{align}
where $(r)_+=\max(r,0)$ and the remainder is uniform for bounded $s$ at fixed subcritical $j$. The smooth contribution starts at $\zeta^2$ by exchange symmetry. The profile peaks at $s=1/3$ with value $2/\sqrt{3}$. At $s=0$, $D\sim B_t(1-4\eta)^{3/4}$ for $B_t\ne0$. If $P=0$, the smooth $\zeta^2$ tide can lead the contrast.

\begin{figure}[!t]
\centering
\includegraphics[width=.98\linewidth]{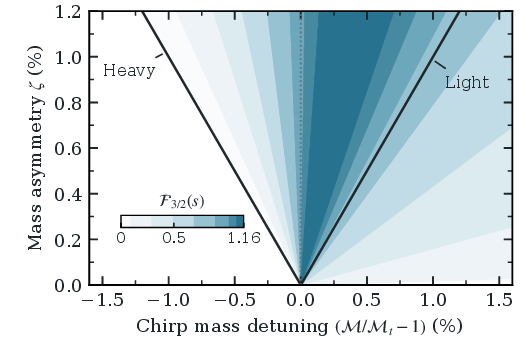}
\caption{Leading binary contrast scaled by $B_t(1-4\eta)^{3/4}$. The solid lines mark the leading order heavy and light crossings. The profile vanishes before the heavy crossing and peaks along $\mathcal M/\mathcal M_t-1=\zeta/3$.}
\label{fig:crossings-map}
\end{figure}

The stars cross at distinct chirp masses (Figure~\ref{fig:crossings-map})
\begin{equation}
 \mathcal M_\pm=\mathcal M_t\frac{(1-\zeta^2)^{3/5}}{1\pm\zeta}.
 \label{eq:crossings}
\end{equation}
For $y=\mathcal M/\mathcal M_\pm-1$ the crossing star has excess mass $M_t y$. If the companion lies on a smooth part of its branch, the leading nonanalytic term is $A_\pm y_+^{3/2}$, where $A_\pm=w(\pm\zeta)C_3M_t^{3/2}$. The crossing masses satisfy $\mathcal M_+/\mathcal M_-=(1-\zeta)/(1+\zeta)$, and $A_+/w(\zeta)=A_-/w(-\zeta)$. These relations follow from the mass map and tidal weights for any shared stellar singularity. The sharp-interface calculation fixes the exponent and the common value $C_3M_t^{3/2}$.

\section{Tidal onset in neutron star models}
\begin{figure}[!t]
\centering
\stackedfigure{.95\linewidth}{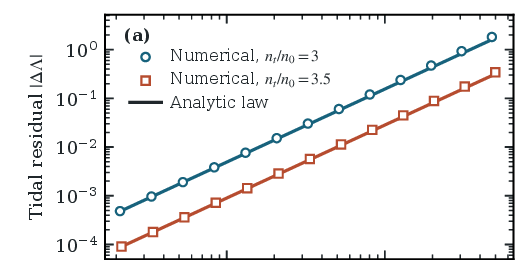}
\caption{(a) Fixed mass tidal residuals for two SFHo transitions~\cite{HanSteiner,SFHo}. Symbols give numerical integrations and lines the leading $|C_3|x^{3/2}$ law. (b) Signed percentage error $100(1-\Delta\Lambda_{\rm model}/\Delta\Lambda_{\rm num})$ for the leading term (dashed) and the series through $x^{5/2}$ (solid). Shading marks $\pm2.6\%$.}
\label{fig:sfho}
\end{figure}

Two connected sequences use the public SFHo table, our crust treatment, and the transition parameters of Han and Steiner. For the first sequence we take $n_t/n_0=3$, $(\eps_+-\eps_-)/\eps_-=0.3$, and unit squared sound speed in the dense phase \cite{HanSteiner,SFHo}. Here $n_t$ is the transition density and $n_0$ the nuclear saturation density. We recover the published threshold of about $1.31\,M_\odot$ with $M_t=1.307\,M_\odot$ and obtain $C_3=-4.91\times10^3\,M_\odot^{-3/2}$. A second SFHo transition at $n_t/n_0=3.5$ with $(\eps_+-\eps_-)/\eps_-=0.2$ and the same sound speed gives a smaller amplitude. Coefficients are evaluated at the threshold stars. In figure~\ref{fig:sfho}, the leading term agrees with the integrations within $1.4\%$ at the smallest mass excess on each sequence. Across the grid, terms through $x^{5/2}$ reduce the maximum relative difference from $11.8\%$ to $2.6\%$.

Matching pressure and matching mass isolate different terms. In the SFHo calculation, matching central pressure gives a positive $O(a^2)$ excess from the larger enthalpy shift of the dilute reference and $U_\Lambda<0$. Matching gravitational mass cancels that term and yields a negative cubic residual through $P<0$. Both residuals approach zero at onset.

An independent integration in areal radius checks the coefficient itself. It solves for enthalpy, enclosed mass, and the quadrupolar logarithmic tidal slope, with separately evaluated interface events, exterior matching, and mass-matching roots. Both schemes use the same SFHo table, crust prescription, and physical tidal junction. At relative tolerance $2.5\times10^{-13}$, extrapolating $\Delta\Lambda/x^{3/2}$ to $x=0$ recovers $C_3$ within $0.30\%$ across three fit intervals for each transition. Table~\ref{tab:coefficients} links this check to the predicted binary contrast. At the threshold chirp mass and fractional mass asymmetry $\zeta=0.01$, the leading term $B_t\zeta^{3/2}$ gives tidal contrasts of $-3.67$ and $-0.86$ for the two sequences.

\begin{table}[t]
\centering
\setlength{\abovecaptionskip}{0pt}
\setlength{\belowcaptionskip}{5pt}
\caption{From stellar onset to binary tidal contrast for the two SFHo sequences tested by independent integration. The relative density jump is $\delta_\varepsilon=(\varepsilon_+-\varepsilon_-)/\varepsilon_-$. The analytic and fitted coefficients $C_3^{\rm an}$ and $C_3^{\rm fit}$ are in units of $M_\odot^{-3/2}$. The areal radius fit extrapolates $\Delta\Lambda/x^{3/2}$ to $x=0$ using a quadratic in $\sqrt{x}$ over $10^{-4}\le x/M_\odot\le 0.003$. The error is the absolute relative difference between these coefficients. The binary amplitude is $B_t=C_3^{\rm an}M_t^{3/2}/2$.}
\label{tab:coefficients}
\small
\setlength{\tabcolsep}{2.25pt}
\begin{tabular}{c c r r r r r}
\hline
$n_t/n_0$ & $\delta_\varepsilon$ & $M_t/M_\odot$ & $C_3^{\rm an}$ & $C_3^{\rm fit}$ & Error (\%) & $B_t$ \\
\hline
$3.0$ & $0.30$ & $1.307$ & $-4910.6$ & $-4903.4$ & $0.146$ & $-3669.6$ \\
$3.5$ & $0.20$ & $1.544$ & $-896.7$ & $-896.3$ & $0.047$ & $-860.4$ \\
\hline
\end{tabular}
\end{table}

At $M_t\simeq1.41M_\odot$ and $j=0.35$, five equation-of-state fits from Read et al. give $B_t$ from $-4.14\times10^3$ to $-1.23\times10^3$. Within this family, the projection is negative at all 15 tested envelope and onset-mass combinations spanning $1.20$--$1.60M_\odot$ \cite{ReadEOS}.

\section{Resolving the sharp tidal onset}
The scaling with mass step separates a sharp crossing from smooth tidal curvature. At fixed $\zeta$, let $T(y)=\widetilde\Lambda$ and form the centered second difference $\delta_\Delta^2 T=T(\Delta)-2T(0)+T(-\Delta)$. For a smooth tide with $|T''|\le\kappa_{\max}$ over the stencil,
\begin{equation}
 |\delta_\Delta^2 T|\le\kappa_{\max}\Delta^2 .
 \label{eq:smooth-bound}
\end{equation}
This follows by integrating $T''$ with the triangular kernel $(\Delta-|y|)_+$. It yields a lower bound on the curvature any smooth fit must admit to reproduce the sampled feature. At an ideal sharp onset, the required curvature grows as $|A_\pm|/\sqrt{\Delta}$ as the mass step decreases.

The smooth curvature and the one-sided $y_+^2$ term have the same response to a centered difference. With $K_\Delta=\delta_\Delta^2 T/\Delta^{3/2}$, both contributions cancel in
\begin{equation}
 J_\Delta=\frac{\sqrt{2}K_{\Delta/2}-K_\Delta}{\sqrt{2}-1}.
 \label{eq:two-scale}
\end{equation}
It tends to $A_\pm$ with $O(\Delta)$ bias for the sharp model and tends to zero as $O(\Delta^{5/2})$ for a smooth tide with four continuous derivatives. A search fits both crossings at the positions fixed by one $M_t$ in eq.~\eqref{eq:crossings}, and compares $J_\Delta/w(\pm\zeta)$. The leading displacement $\Delta/3$ of the single-step extremum relates its position to the threshold used in the fit.

The direction of the singularity also follows from the component mass map. At a crossing let $\tau=\ln(m_i/M_t)$ in the plane $(\ln(\mathcal M/\mathcal M_t),\zeta)$. A centered stencil in any unit direction $\hat{\boldsymbol d}$ gives $K_\Delta\to A_i|\nabla\tau\cdot\hat{\boldsymbol d}|^{3/2}$. The response is strongest normal to the curve of constant component mass and vanishes along its tangent.

\begin{figure}[t]
\centering
\stackedfigure{.95\linewidth}{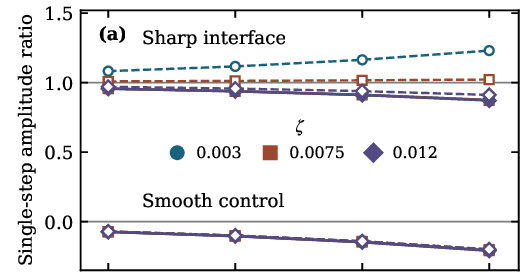}
\caption{SLy integrations at $j=0.35$ with dense phase $c_s^2=1/3$. (a) $K_\Delta/A_\pm$. (b) $J_\Delta/A_\pm$. The sharp and smooth limits are unity and zero. Filled and open symbols mark the heavy and light crossings. Triangles show rounding at $\zeta=0.0075$ and $\Delta p/p_t=3\times10^{-4}$, centered on the nominal sharp crossings.}
\label{fig:pair}
\end{figure}

At $\Delta=10^{-4}$, the estimator $J_\Delta$ recovers both sharp crossing amplitudes within $0.042\%$ across the three SLy mass ratios in figure~\ref{fig:pair}, with the component masses fixed at their input values. The unbroken SLy response is below $10^{-6}$ of the sharp amplitude. The rounded model retains $47\%$ at that step and over $99\%$ at $\Delta=8\times10^{-4}$. Sensitivity to rounding comes primarily from the finer step. The curvature bound can also test smooth binary Love fits with a specified curvature ceiling \cite{YagiYunes}.

The estimator tests the local shape of a calculated tidal sequence; it does not establish detectability. For $\zeta=0.0075$, the logarithmic separation of the two chirp masses is approximately $0.015$, compared with a component log-mass standard deviation of $0.043$ in a GW170817 proxy \cite{GW170817,GWTCData,GWTCNoise}. Independent tidal errors with standard deviation $\sigma$ at each of the five stencil points give a standard deviation $\sqrt{70}\,\sigma/[(\sqrt{2}-1)\Delta^{3/2}]$ in $J_\Delta$. The two crossings are therefore a theoretical prediction, not a feature identified in current data.

\section{Stability and transition width}
Near the critical jump the local amplitude grows and the stable mass interval shrinks. For $d<0$ as $j\to1^-$, set $L=k/|d|$ and $x_*=k^3/d^2$. For $y=a/L$ and $u=(M-M_t)/x_*$, the expansion $u=y^2-y^3+O(L)$ holds with two derivatives on bounded intervals. Its first maximum tends to $(2/3,4/27)$ in $(y,u)$. In the polytrope and SLy models this marks radial instability for rapid conversion. Slow conversion permits stable configurations beyond it \cite{Pereira}.

On the threshold chirp line, the fold satisfies
\begin{equation}
 \zeta_{\rm f}\sim\frac{4k^3}{27M_t d^2},\qquad
 D_{\rm f}\sim\frac{4d_0 P}{27}\left(\frac{k}{|d|}\right)^3 .
\end{equation}
Both carry the leading factor $(1-j)^3/j^2$ as $j\to1^-$ with $P\ne0$. In SLy, increasing $j$ from $0.85$ to $0.98$ takes $\zeta_{\rm f}$ from $8.79\times10^{-5}$ to $1.35\times10^{-7}$ and $D_{\rm f}$ from $-0.1864$ to $-2.44\times10^{-4}$. For $j>1$ and $d<0$, rescaling by $|k|$ gives the descending local form $-y^2-y^3$. Any subsequent stable branch involves larger cores, whose tidal contrast depends on the dense EOS.

A rounded transition recovers a smooth tidal response at sufficiently small mass asymmetry. In a mixed phase the transition width depends on the phases and interface tension \cite{Maslov}. An interpolated pressure half-width $\Delta p$ gives the asymmetry scale $\zeta_w=[M_c(p_t+\Delta p)-M_c(p_t-\Delta p)]/(2M_t)$, where $M_c$ is the mass of the rounded sequence at a given central pressure. In the numerical test, the density blends the dilute continuation with the constant sound-speed dense branch across $[p_t-\Delta p,p_t+\Delta p]$. The dense fraction is $6u^5-15u^4+10u^3$ for $u=(p-p_t+\Delta p)/(2\Delta p)$ in this interval, and is held at zero or one on the respective sides. For $\zeta\ll\zeta_w$ the rounded-to-sharp ratio scales as $(\zeta/\zeta_w)^{1/2}$, restoring a quadratic contrast. Near the critical jump, sampling the sharp regime requires $\zeta_w\ll\zeta_{\rm f}$.

In SLy at $j=0.35$, half-widths $\Delta p/p_t=3\times10^{-4},10^{-3},3\times10^{-3}$ give $\zeta_w=7.65\times10^{-5},2.54\times10^{-4},7.57\times10^{-4}$. We define the full contrast using the hybrid tides and the transition contrast using the hybrid minus dilute tides at the same component masses. We require both the sharp and rounded full contrasts to agree with $B_t\zeta^{3/2}$ within $10\%$, and the rounded transition contrast to agree with its sharp counterpart within $10\%$. These three tests hold at sampled asymmetries from $\zeta=8.0\times10^{-5},3.2\times10^{-4},8.0\times10^{-4}$, respectively, through $\zeta\simeq10^{-3}$. The models with half widths $10^{-2}p_t$ and $3\times10^{-2}p_t$ lie outside this accuracy range on the sampled grid.

For a continuous onset with density excess $D_h(h-h_t)^m$ at fixed enthalpy and $m>0$, core integration and fixed mass projection give, for $P\ne0$,
\begin{equation}
 \Delta\Lambda\sim 2\pi D_h A^m B(3/2,m+1)P
 \left(\frac{x}{A U_M}\right)^{3/2+m},
\end{equation}
Here $B$ is the Euler beta function. The leading profile $\zeta^q\mathcal F_q(s)$, with $q=3/2+m$, dominates the smooth tide for $m<1/2$ and has the same order as the smooth tide for $m=1/2$. The first adjacent-interval slopes for $m=0.25,0.5,1,2$ are $1.82,2.05,2.51,3.51$ for the polytrope and $1.80,2.03,2.51,3.50$ for SLy.

\section{Conclusions}
A sharp phase transition changes the leading mass ratio dependence of the binary tide at onset. We derive the $3/2$ law at fixed gravitational mass and obtain its coefficient from the threshold star and the density jump. At the threshold chirp mass, the resulting $(1-4\eta)^{3/4}$ term dominates the smooth $O(1-4\eta)$ contribution near equal masses for $C_3\ne0$. The shared threshold and the known tidal weights link the two crossings. The two crossing locations encode the onset mass, and the two amplitudes, after division by their tidal weights, give the same stellar coefficient. A finite pressure width restores the smooth mass dependence at sufficiently small asymmetry. These relations give a local analytic benchmark for tidal models of binary inspiral.

\appendix
\section{Core matching}\label{app:matching}

Let $y_\ell=z+\ell$, $b=2\ell+1$, and $f=1-2v$. Within each phase the hydrostatic and tidal equations read
\begin{align}
 rh'&=-g,\qquad rv'=4\pi r^2\eps-v,\notag\\
 rz'&=-bz-z^2-(\ell+z)F_1-Q_1,\notag\\
 g&=(v+4\pi r^2p)/f,\notag\\
 F_1&=[2v-4\pi r^2(\eps-p)]/f,\notag\\
 Q_1&=\frac{4\pi r^2(5\eps+9p+\dd\eps/\dd h)-2\ell(\ell+1)v}{f}
       -4g^2.\label{eq:coreflow}
\end{align}
The dilute threshold has $h(r)=h_t-Ar^2+O(r^4)$, $v(r)=v_2r^2+O(r^4)$ with $v_2=4\pi\eps_-/3$, and $z(r)=O(r^2)$. Its central linearization has rows $(0,-1,0)$, $(0,-1,0)$ and $(0,2\ell^2,-b)$, up to $O(r^2)$. Factoring out the powers of $r$ gives the modes $U,V$ of Sec.~\ref{sec:fixed-mass} and the purely tidal mode $W=r^{-b}[(0,0,1)^{\mathsf T}+O(r^2)]$. The matrix $B(r)=[U,rV,r^b W]$ and its inverse are bounded at the center. The forward propagator is
\begin{equation}
 \Phi(r,s)=B(r)\operatorname{diag}(1,s/r,(s/r)^b)B(s)^{-1}.
\end{equation}

First propagate the regular core tide without applying the physical junction. Relative to the dilute star with $h_c=h_t+\alpha a^2$, the auxiliary envelope perturbation $X$ has $X_h(a)=X_v(a)=d_0a^2+O(a^4)$ and $X_z(a)=O(a^2)$. Resolving these data in the shifted mode basis gives coefficients $O(a^4)$, $d_0 a^3+O(a^5)$ and $O(a^{b+2})$. On $a\le r\le r_\star$ for fixed small $r_\star$, variation of constants with the bounded propagator controls the quadratic source $N=O(|X|^2)$. The linear bound is $O(a^3/r+a^4)$ and the integral of its square against $\dd r/r$ is $O(a^4)$. A bootstrap on the nonlinear correction closes the same bound for $X$. The inverse mode matrix weights the projected source by $1,r,r^b$ in the measure $\dd r/r$. The regular correction is therefore $O(a^4)$ and cancels in the fixed-mass projection. In the singular projection the leading dual row is $r(e_v^{\mathsf T}+O(r^2))$, where $e_v$ selects $v$. The mass equation gives $N_v=O(r^2|X|^2)$, so this projection contributes $O(a^6)$. The auxiliary tidal correction is also $O(a^6)$ for $\ell=2$. The regular surface map has quadratic error $O(a^6)$ on the shifted incoming data.

Write $A_+=2\pi(\eps_++3p_t)/3$, and use subscript $h$ for the within-phase enthalpy derivative at $p_t$. Integrating $4\pi r^2\eps$ in the core and the shifted dilute model gives the coefficient $B_v$ of $a^4$ in $v_+(a)-\bar v(a)$. With $V_v=r^{-1}+b_v r+O(r^3)$, the fifth-order correction to the singular amplitude is
\begin{align}
 B_v&=\frac{8\pi}{15}(A_+\eps_{+,h}-A\eps_{-,h})
              +\frac{4\pi}{3}d_0\eps_{-,h},\notag\\
 b_v&=2\pi\eps_{-,h},\qquad \nu_5=B_v-d_0b_v .
\label{eq:localfive}
\end{align}
The projection can be made on the shifted dilute star before taking $a\to0$. Let $\bar M$ be its mass and $\delta M=M(a)-\bar M$. Then $\delta M=O(a^3)$, so expanding the dilute tide at $\bar M+\delta M$ contributes $(U_\Lambda/U_M)\delta M+O(a^6)$, with the slope evaluated on the shifted star. This subtraction removes every regular mode contribution through fifth order. Adding any regular component $cU$ to the normalized singular mode $V$ changes both surface components in the projection by compensating amounts, leaving $P$ invariant.

At a general dilute $h_c$, the projected mode is $P(h_c)=V_\Lambda-U_\Lambda V_M/U_M$. Expanding it about $h_t$ accounts for the term $d_0\alpha\partial_{h_t}P$ in $F_\Lambda$. For the quartic mass coefficient, define $H_4$ as the $r^4$ coefficient of $h$ on the threshold and $b_h$ as the $r$ coefficient of $V_h$. Equation~\eqref{eq:coreflow} gives
\begin{align}
 H_4&=A[\pi(\eps_{-,h}/5+p_{-,h})-v_2],\notag\\
 b_h&=-b_v-4\pi(p_{-,h}+2p_t)-4v_2,\notag\\
 e&=\tfrac12\alpha^2\partial_{h_t}U_M
   +U_M[\alpha A_h-H_4-B_v\notag\\
   &\hspace{3.1em}{}-d_0(b_h-b_v)-d_0^2].
\label{eq:massquartic}
\end{align}
Here $A_h$ differentiates the dilute central curvature. The terms in brackets are the initial quartic regular projection and the integrated enthalpy source $-2(d_0a^3/r)^2$, which gives $-d_0^2a^4$.

To restore the physical junction, let $w=y_\ell-y_{\ell,\mathrm{aux}}$ at fixed equilibrium and $F=1+F_1$. Its initial value is
\begin{align}
 w(a)&=-J(a),\qquad
 J(a)=\frac{4\pi a^3(\eps_+-\eps_-)}{m(a)+4\pi a^3p_t},\notag\\
 J_0&=\lim_{a\to0}J(a)=\frac{3(\eps_+-\eps_-)}{\eps_++3p_t}.
\end{align}
The difference satisfies $rw'=-(2y_{\ell,\mathrm{aux}}+F)w-w^2$. Define $S_a(r)=\exp[-\int_a^r(2y_{\ell,\mathrm{aux}}+F)\dd s/s]$ and $I_a(r)=\int_a^r S_a(s)\dd s/s$. The exact solution is $w=-J(a)S_a/(1-J(a)I_a)$. Near the center $2y_{\ell,\mathrm{aux}}+F=b+O(r^2)$, giving $I_a(r_\star)=b^{-1}+O(a^2)$ and attenuation proportional to $a^b$. Since $J_0<3$ and $b\ge5$, the denominator has a positive limit. The shifted-envelope bound above controls the relative error in transferring the jump to the surface at $O(a^2[1+|\log(a/r_\star)|])$. In a pole-free tidal chart, for $\ell=2$ this gives
\begin{align}
 T_\Lambda&=-\frac{J_0}{1-J_0/5}\frac{\mathcal P_t}{R_t^5}
                 \partial_y\Lambda(C_t,y_{2,t}(R_t)),\notag\\
 \mathcal P_t&=\exp\left[-\int_0^{R_t}(2y_{2,t}+F_t-5)
                                \frac{\dd s}{s}\right],
\label{eq:jumpfive}
\end{align}
where $R_t$ and $C_t=M_t/R_t$ are the threshold radius and compactness. The derivative holds $C_t$ fixed in the exterior Love number map. Regular continuation can use $(H_\ell,H_\ell')$ through a pole of the logarithmic derivative. Equations~\eqref{eq:localfive}--\eqref{eq:jumpfive} determine $e$ and $F_\Lambda$ in the mass reversion in Eq.~\eqref{ccoeff}.


\begin{thebibliography}{30}
\raggedright
\bibitem{Flanagan} E.~E.~Flanagan and T.~Hinderer, \href{https://doi.org/10.1103/PhysRevD.77.021502}{Phys. Rev. D \textbf{77}, 021502(R) (2008)}.
\bibitem{GW170817} B.~P.~Abbott \textit{et al.}, \href{https://doi.org/10.1103/PhysRevX.9.011001}{Phys. Rev. X \textbf{9}, 011001 (2019)}.
\bibitem{Fattoyev} F.~J.~Fattoyev, J.~Piekarewicz, and C.~J.~Horowitz, \href{https://doi.org/10.1103/PhysRevLett.120.172702}{Phys. Rev. Lett. \textbf{120}, 172702 (2018)}.
\bibitem{AnwerAdel} H.~Anwer and A.~Adel, \href{https://doi.org/10.1103/hh1n-chmt}{Phys. Rev. D \textbf{113}, 063022 (2026)}.
\bibitem{Reed} B.~T.~Reed, F.~J.~Fattoyev, C.~J.~Horowitz, and J.~Piekarewicz, \href{https://doi.org/10.1103/PhysRevLett.126.172503}{Phys. Rev. Lett. \textbf{126}, 172503 (2021)}.
\bibitem{Lindblom} L.~Lindblom, \href{https://doi.org/10.1103/PhysRevD.58.024008}{Phys. Rev. D \textbf{58}, 024008 (1998)}.
\bibitem{Bejger} M.~Bejger, P.~Haensel, and J.~L.~Zdunik, \href{https://doi.org/10.1111/j.1365-2966.2005.08933.x}{Mon. Not. R. Astron. Soc. \textbf{359}, 699 (2005)}.
\bibitem{HanSteiner} S.~Han and A.~W.~Steiner, \href{https://doi.org/10.1103/PhysRevD.99.083014}{Phys. Rev. D \textbf{99}, 083014 (2019)}.
\bibitem{ChatHan} K.~Chatziioannou and S.~Han, \href{https://doi.org/10.1103/PhysRevD.101.044019}{Phys. Rev. D \textbf{101}, 044019 (2020)}.
\bibitem{Bauswein} A.~Bauswein \textit{et al.}, \href{https://doi.org/10.1103/PhysRevLett.122.061102}{Phys. Rev. Lett. \textbf{122}, 061102 (2019)}.
\bibitem{RaithelMost} C.~A.~Raithel and E.~R.~Most, \href{https://doi.org/10.1103/PhysRevLett.130.201403}{Phys. Rev. Lett. \textbf{130}, 201403 (2023)}.
\bibitem{LaskyEtAl} P.~D.~Lasky, A.~Clevinger, A.~G.~da Silva, R.~L.~S.~Farias, and V.~Dexheimer, \href{https://arxiv.org/abs/2610.27287}{arXiv:2610.27287}.
\bibitem{Takatsy} J.~Tak\'atsy and P.~Kov\'acs, \href{https://doi.org/10.1103/PhysRevD.102.028501}{Phys. Rev. D \textbf{102}, 028501 (2020)}.
\bibitem{Seidov} Z.~F.~Seidov, \href{https://ui.adsabs.harvard.edu/abs/1971SvA....15..347S/abstract}{Sov. Astron. \textbf{15}, 347 (1971)}.
\bibitem{Kaempfer} B.~K\"ampfer, \href{https://doi.org/10.1016/0370-2693(81)90065-4}{Phys. Lett. B \textbf{101}, 366 (1981)}.
\bibitem{Alford} M.~G.~Alford, S.~Han, and M.~Prakash, \href{https://doi.org/10.1103/PhysRevD.88.083013}{Phys. Rev. D \textbf{88}, 083013 (2013)}.
\bibitem{Hinderer} T.~Hinderer, \href{https://doi.org/10.1086/533487}{Astrophys. J. \textbf{677}, 1216 (2008)}.
\bibitem{Damour} T.~Damour and A.~Nagar, \href{https://doi.org/10.1103/PhysRevD.80.084035}{Phys. Rev. D \textbf{80}, 084035 (2009)}.
\bibitem{Postnikov} S.~Postnikov, M.~Prakash, and J.~M.~Lattimer, \href{https://doi.org/10.1103/PhysRevD.82.024016}{Phys. Rev. D \textbf{82}, 024016 (2010)}.
\bibitem{Wade} L.~Wade \textit{et al.}, \href{https://doi.org/10.1103/PhysRevD.89.103012}{Phys. Rev. D \textbf{89}, 103012 (2014)}.
\bibitem{SFHo} A.~W.~Steiner, M.~Hempel, and T.~Fischer, \href{https://doi.org/10.1088/0004-637X/774/1/17}{Astrophys. J. \textbf{774}, 17 (2013)}.
\bibitem{ReadEOS} J.~S.~Read, B.~D.~Lackey, B.~J.~Owen, and J.~L.~Friedman, \href{https://doi.org/10.1103/PhysRevD.79.124032}{Phys. Rev. D \textbf{79}, 124032 (2009)}.
\bibitem{YagiYunes} K.~Yagi and N.~Yunes, \href{https://doi.org/10.1088/0264-9381/33/13/13LT01}{Class. Quantum Grav. \textbf{33}, 13LT01 (2016)}.
\bibitem{GWTCData} LIGO Scientific Collaboration and Virgo Collaboration, GWTC-1 parameter estimation samples, \href{https://dcc.ligo.org/LIGO-P1800370-v5/public}{LIGO-P1800370-v5} (2020).
\bibitem{GWTCNoise} LIGO Scientific Collaboration and Virgo Collaboration, GWTC-1 power spectra, \href{https://doi.org/10.7935/KSX7-QQ51}{LIGO-P1900011-v1} (2019).
\bibitem{Pereira} J.~P.~Pereira, C.~V.~Flores, and G.~Lugones, \href{https://doi.org/10.3847/1538-4357/aabfbf}{Astrophys. J. \textbf{860}, 12 (2018)}.
\bibitem{Maslov} K.~Maslov \textit{et al.}, \href{https://doi.org/10.1103/PhysRevC.100.025802}{Phys. Rev. C \textbf{100}, 025802 (2019)}.
\end{thebibliography}
\end{document}